\documentclass{iopjournal}
\usepackage{amsmath,amssymb,amsthm,booktabs}
\usepackage[section]{placeins}
\newtheorem{proposition}{Proposition}
\newcommand{\kB}{k_{\mathrm B}}
\newcommand{\NAE}{\mathrm{NAE}}
\usepackage{xcolor}
\newcommand{\new}[1]{#1}
\newcommand{\newon}{}
\newcommand{\newoff}{}
\makeatletter
\renewcommand{\articletype}[1]{{\vspace*{-8mm}\noindent\large\sf To be submitted to J.\ Phys.\ A: Math.\ Theor.}\par
  \vspace*{6mm}\noindent{\scriptsize\sf\bfseries\MakeUppercase{#1}}\par\vspace{2mm}}
\makeatother
\begin{document}

\articletype{Paper}

\title{Exact residual entropy of the monotile artificial spin ice and the sign of Pauling's error}

\author{Josep Batle}

\affil{CRISP -- Centre de Recerca Independent de sa Pobla, 07420 sa Pobla, Balearic Islands, Spain}

\email{batlequantum@gmail.com}

\keywords{artificial spin ice, aperiodic monotile, residual entropy, Pauling estimate, Kac--Ward determinant, vertex frustration}

\begin{abstract}
An artificial spin ice whose nanomagnets lie along the edges of the hat tiling, the tiling of the
plane by the aperiodic monotile, or einstein (from the German \emph{ein Stein}, `one stone'), of
Smith, Myers, Kaplan and Goodman-Strauss, has a macroscopically degenerate ground state in which
one magnetic excitation is caged on every reflected tile. We show that the two vertices able to
carry this excitation act together as a single not-all-equal constraint on three groups of
magnets, so that the ground states are those of a zero-temperature Ising antiferromagnet on a
planar network of corner-sharing triangles, with one triangle per tile and one more per reflected
tile. Counting corners gives the frequency of every element of this network in the infinite
tiling and, with it, a closed Pauling estimate of the entropy per magnet,
$\frac{1}{10}\bigl[\ln\frac32+f\ln6\bigr]=0.063360$, where $f=(3-\sqrt5)/6$ is the frequency of
reflected tiles. Writing every vertex rule as a decorated star turns the number of ground states
into a Kac--Ward determinant, which we evaluate exactly for patches of up to 54\,289 tiles; an
expansion over the supertiles of the substitution then gives the bulk entropy $0.06260(1)\,\kB$
per magnet. Pauling's estimate is therefore 1.2\% too high, an error comparable in size to that
for water ice but of the opposite sign. For the ice rule Pauling's count is a rigorous lower
bound; we show that the same holds for not-all-equal networks in which every group of magnets has
at most two legs and every loop of the high-temperature expansion is positive, and that the
monotile network violates both conditions, since every reflected tile lies on two of the shortest
loops and both are negative. The probability that the caged excitation occupies its doubly
degenerate position is about 0.64 rather than the 2/3 of independent tiles, and its values form
two separate bands across the tiling. \new{The inverse of the same Kac--Ward matrix gives the
correlation of any two magnets as a determinant of small order; the correlations decay
exponentially with the distance, with a correlation length of 4.2 short edges.}
\end{abstract}

\section{Introduction}

Wang, Museur, Macauley, Colbois, Berchialla, Flicker, Derlet and Heyderman~\cite{wang}
have fabricated and simulated an artificial spin ice whose nanomagnets lie along the
edges of the hat tiling, the tiling of the plane by the aperiodic monotile discovered by
Smith, Myers, Kaplan and Goodman-Strauss~\cite{hat}. An aperiodic monotile is also called an
einstein, from the German \emph{ein Stein}, `one stone', and the array was accordingly named the
Einstein artificial spin ice; we shall call it the monotile spin ice. A hat tiling contains the
hat and its mirror image; the mirror image, which we call the antihat, is the less frequent of the two.
In the model with nearest-neighbour dipolar couplings, the authors find that every ground
state carries exactly one magnetic excitation on each antihat, and that the set of ground
states is macroscopically degenerate. Arrays in which not all the vertices can be in their
lowest-energy configuration at once were called vertex-frustrated by Morrison, Nelson and
Nisoli~\cite{nisoli}, who showed that the freedom in placing the vertices left in an excited
level, the unhappy vertices, can produce an extensive residual entropy; the monotile spin ice is
an aperiodic member of this class. Thermodynamic integration of Monte Carlo data for a
patch of 763 tiles gives a residual entropy close to $0.062\,\kB$ per magnet, and an
estimate that treats clusters of magnets as independent gives $0.072\,\kB$. The authors
attribute the difference to correlations neglected by the estimate, and they mention
tensor networks and Husimi trees as possible routes to an analytical expression, which
they leave for future work. Artificial spin ices on other aperiodic tilings, \new{a hexagonal golden-mean tiling by rhombuses}
and the Ammann--Beenker tiling, have also been studied by Monte Carlo
simulation~\cite{weightman1,weightman2}; in the first case the residual entropy was likewise
obtained by thermodynamic integration.

The residual entropy of an ice-type system is the number that Pauling estimated for
water ice in 1935, by treating the local rules as statistically independent~\cite{pauling}.
Pauling's estimate is rarely exact, but it is often close, and the size and sign of its
error measure the correlations that the local rules create. For the Ising antiferromagnet
on the kagome lattice, for instance, the estimate is $\ln2+\tfrac23\ln\tfrac34=0.50136$ per
spin, against the exact value $0.50183$ obtained by Kan\^o and Naya~\cite{kano}. The present
contribution obtains the residual entropy of the monotile spin ice in the same
spirit, with two additional ingredients. The first is a reduction that makes the
frequencies of all the local elements exactly computable, so that the Pauling estimate
becomes a closed formula. The second is an exact evaluation of the remaining correlations
for large patches, by means of the Kac--Ward determinant of planar Ising
models~\cite{kacward,cimasoni}.

The present contribution is divided as follows. Section~\ref{sec:model} defines the model
and derives the local rules from pair couplings. Section~\ref{sec:loop} describes the
rigid groups of magnets and the frustrated loop attached to each antihat.
Section~\ref{sec:triangle} shows that the two vertices able to carry the excitation
of an antihat act as one not-all-equal constraint, and identifies the reduced model.
Section~\ref{sec:freq} gives the frequencies and the Pauling formula.
Section~\ref{sec:kw} evaluates the number of ground states exactly with the Kac--Ward
determinant and extracts the bulk entropy. Section~\ref{sec:loops} develops the loop expansion that organises the correction.
Section~\ref{sec:pauling} compares the accuracy and the sign of Pauling's estimate with those
for other ice-type systems and gives a condition under which it is a lower bound, and
Section~\ref{sec:position} computes where the caged excitation sits, antihat by antihat. \new{Section~\ref{sec:corr} obtains the correlations between rigid groups from the inverse of the
Kac--Ward matrix and shows that they decay exponentially.} Finally, some conclusions are drawn in Section~\ref{sec:concl}.

\section{Model and local rules}\label{sec:model}

The hat is a union of eight kites of the kite tiling obtained by superposing a tiling by
regular hexagons and the triangular tiling dual to it. Its boundary consists of short
edges, of length $a$, and long edges, of length $\sqrt3\,a$; two of the eight short edges
are collinear. The two orientations of the tile occur in a hat tiling in the ratio
$\varphi^4:1$, with $\varphi$ the golden ratio, as follows from the substitution rule of
Ref.~\cite{hat}. The frequency of antihats is therefore
\begin{equation}
f=\frac{1}{1+\varphi^{4}}=\frac{3-\sqrt5}{6}\simeq0.1273 .
\end{equation}

Following Ref.~\cite{wang}, one nanomagnet is placed on every short edge and two on every
long edge. Every edge is shared by two tiles, so there are $(8+2\cdot6)/2=10$ magnets per
tile. Each magnet is an Ising variable, its moment pointing one way or the other along the
edge. The vertices of the tiling are of three geometric kinds, according to the point of
the kite tiling at which they sit: hexagon centres, where long edges meet at multiples of
$60^\circ$; hexagon vertices, where short edges meet at multiples of $120^\circ$; and
midpoints of hexagon edges, where short and long edges meet at right angles. The
combinations that occur in a hat tiling are the following: a \emph{bend}, where two edges
meet; a \emph{Y vertex}, where three short edges or three long edges meet at $120^\circ$;
a \emph{T vertex}, where two collinear short edges (the arms) meet a perpendicular long
edge (the stem); and a \emph{cross}, where two collinear short edges meet two collinear
long edges.

For two magnets that meet at a vertex, let $s=+1$ when the moment points towards the
vertex and $s=-1$ otherwise, let $d_1,d_2$ be the distances of the two moments from the
vertex and $\theta$ the angle between their edges. For point dipoles of moment $\mu$ the
interaction energy is $(\mu_0\mu^2/4\pi)\,K\,s_1s_2$ with
\begin{equation}
K=\frac{1}{r^{3}}\Bigl[\cos\theta+\frac{3\,(d_1-d_2\cos\theta)(d_2-d_1\cos\theta)}{r^{2}}\Bigr],
\qquad r^{2}=d_1^{2}+d_2^{2}-2d_1d_2\cos\theta .
\label{eq:K}
\end{equation}
For the angles that occur, $90^\circ$, $120^\circ$ and $180^\circ$, $K$ is positive: two
magnets at a vertex prefer that one points in and the other out. \new{In the arrays of
Ref.~\cite{wang} the nanomagnets all have the same size and each of them is placed individually
along its edge. As an illustration we take the moments at the centres of the short edges and of
the two halves of the long edges} ($d=a/2$ on a short edge, $d=\sqrt3a/4$ for the nearer magnet of a
long edge)\new{. With} $a=1$, Eq.~\eqref{eq:K} gives $K=2$ for the two arms of a T vertex,
$K=5.13$ for an arm and the stem, $K=2.69$ and $4.15$ for the short and long Y vertices,
and $K=5.13$, $2$ and $3.08$ for the perpendicular, short--short and long--long pairs of a
cross. As an example, for an arm and the stem of a T vertex, $\theta=90^\circ$,
$d_1=\tfrac12$, $d_2=\tfrac{\sqrt3}{4}$, $r^2=\tfrac{7}{16}$, and
$K=3d_1d_2/r^5=5.13$. The energy of a vertex is the sum over its pairs, and its levels
are as follows.
\begin{itemize}\setlength{\itemsep}{1pt}
\item Bend: the ground state has one moment in and one out.
\item Y vertex, with three equal couplings: the six states that are neither all in nor
all out are degenerate ground states.
\item T vertex, with arm variables $s_1,s_2$ and stem variable $s_3$: the energy is
$K_{\rm aa}s_1s_2+K_{\rm as}(s_1+s_2)s_3$. Since $K_{\rm as}>K_{\rm aa}$, the ground
state has both arms pointing in and the stem out, or the reverse (2 states). In the first
excited level the arms are head to tail and the stem is free (4 states), at an energy
$2(K_{\rm as}-K_{\rm aa})=6.26$ above the ground state. At the top level all three moments
point in or all point out (2 states).
\item Cross: the ground state has both short arms in and both long arms out, or the
reverse (2 states).
\end{itemize}
These are the levels on which Ref.~\cite{wang} is based: its authors state that the Y
vertices are the only ones with a degenerate ground state, and that randomly oriented
moments populate the three levels of a T vertex in the proportions 25\%, 50\% and 25\%,
which are the degeneracies 2, 4 and 2 found here. Two magnets on the same long edge are
head to tail in every low-energy state, so that each edge of the tiling carries one binary
variable.

Following Ref.~\cite{wang}, a \emph{ground state} is a configuration in which every bend, Y
vertex and cross is in its ground level and the number of T vertices in their first
excited level is the smallest possible. \new{These are the ground states of the pair Hamiltonian
when the excitation of a T vertex is the cheapest way of removing the contradiction that every
antihat creates among the local rules (Section~\ref{sec:loop}). The other ways are to break one
of the rules through which the contradiction passes. On each of the 20 and 147 frustrated antihats of
the supertiles H$_2$ and H$_3$ of Section~\ref{sec:loop} these are, besides the two T vertices that
can carry the excitation, four bends of two short edges at $120^\circ$, three bends of two long
edges, three bends of a short and a long edge, two crosses, and the pairs of magnets of six long
edges. Let $K_\parallel$ and
$K_{\ell\ell}$ denote the couplings of two collinear short edges and of two collinear long edges,
$K_\perp$ that of a short and a long edge at a right angle (they are $K_{\rm aa}$ and $K_{\rm as}$ at
a T vertex), $K_{\rm Y}^{\rm S}$ and
$K_{\rm Y}^{\rm L}$ those of two short edges and of two long edges at $120^\circ$, and
$K_{\rm p}$ that of the two magnets of a long edge. The T vertices and the crosses have the
ground levels listed above when $K_\perp>K_\parallel$ and $K_\perp>K_{\ell\ell}$. A T
excitation costs $2(K_\perp-K_\parallel)$, breaking a bend or the pair of a long edge of coupling
$K$ costs $2K$, and the cheapest excitation of a cross costs
$4K_\perp-2K_\parallel-2K_{\ell\ell}$, which exceeds the cost of a T excitation when
$K_\perp>K_{\ell\ell}$. The definition therefore requires
\begin{equation}
K_\perp>K_\parallel,\qquad K_\perp>K_{\ell\ell},\qquad
K_\perp-K_\parallel<\min\bigl(K_{\rm Y}^{\rm S},K_{\rm Y}^{\rm L},K_{\rm p}\bigr).
\label{eq:cond}
\end{equation}
We have minimized the pair Hamiltonian exactly, magnet by magnet, on the supertiles H$_1$ and
P$_2$ for 300 sets of couplings drawn at random: its ground states are those of the definition,
in energy and in number, for the 56 sets that satisfy Eq.~\eqref{eq:cond}, and for none of the
others.

The moments placed at the centres of the edges do not satisfy the last condition, since
$K_\perp-K_\parallel=3.13$ exceeds $K_{\rm Y}^{\rm S}=2.69$ and $K_{\rm p}=3.08$: breaking a
$120^\circ$ bend of two short edges costs $5.39$ and reversing one of the two magnets of a long
edge $6.16$, against $6.26$ for a T excitation. With these couplings the exact ground states
have a broken bend on every antihat, lie $0.87$ below the states of the definition for each
antihat, and are more numerous. The order of these energies thus depends on the positions and
shapes of the nanomagnets. In Ref.~\cite{wang} the individual placement leaves three distinct
gaps between neighbouring magnets, an excited T vertex is reported to be slightly more
favourable than a reversed magnet on a long edge, and at low temperature the simulations retain
one excited T vertex per antihat and no reversed magnet on a long edge. Equation~\eqref{eq:cond}
also holds in the limit opposite to the point dipole, in which the interaction of two magnets is that
of the magnetic charges $\pm q$ at their ends nearest to the vertex. If these ends lie at the same
distance $g$ from the vertex, their separation is $2g\sin(\theta/2)$ and the energy is
$(\mu_0q^2/4\pi)\,K\,s_1s_2$ with $K=1/[2g\sin(\theta/2)]$, so that $K_\perp-K_\parallel=0.21/g$
lies below $K_\parallel=K_{\rm p}=0.50/g$ and $K_{\rm Y}^{\rm S}=K_{\rm Y}^{\rm L}=0.58/g$,
while $K_{\ell\ell}=0.50/g<K_\perp=0.71/g$. For these
couplings the exact ground states of the pair Hamiltonian on the six supertiles of levels 1 and
2 coincide, in energy and in number, with those counted in Section~\ref{sec:kw}.} We adopt the
definition of Ref.~\cite{wang}\new{, that is, couplings that satisfy Eq.~\eqref{eq:cond}}.

\section{Rigid groups and the frustrated loop of the antihat}\label{sec:loop}

A bend, a cross and a T vertex in its ground level each fix the relative orientation of all
the edges that meet there. We call \emph{rigid group} a maximal set of edges whose relative
orientations are fixed in this way; a rigid group has two states, related by reversal of
all its moments. A Y vertex does not fix relative orientations: it only forbids the two
states in which its three moments all point in or all point out.

\begin{figure}[!htb]
\centering
\includegraphics[width=0.84\textwidth]{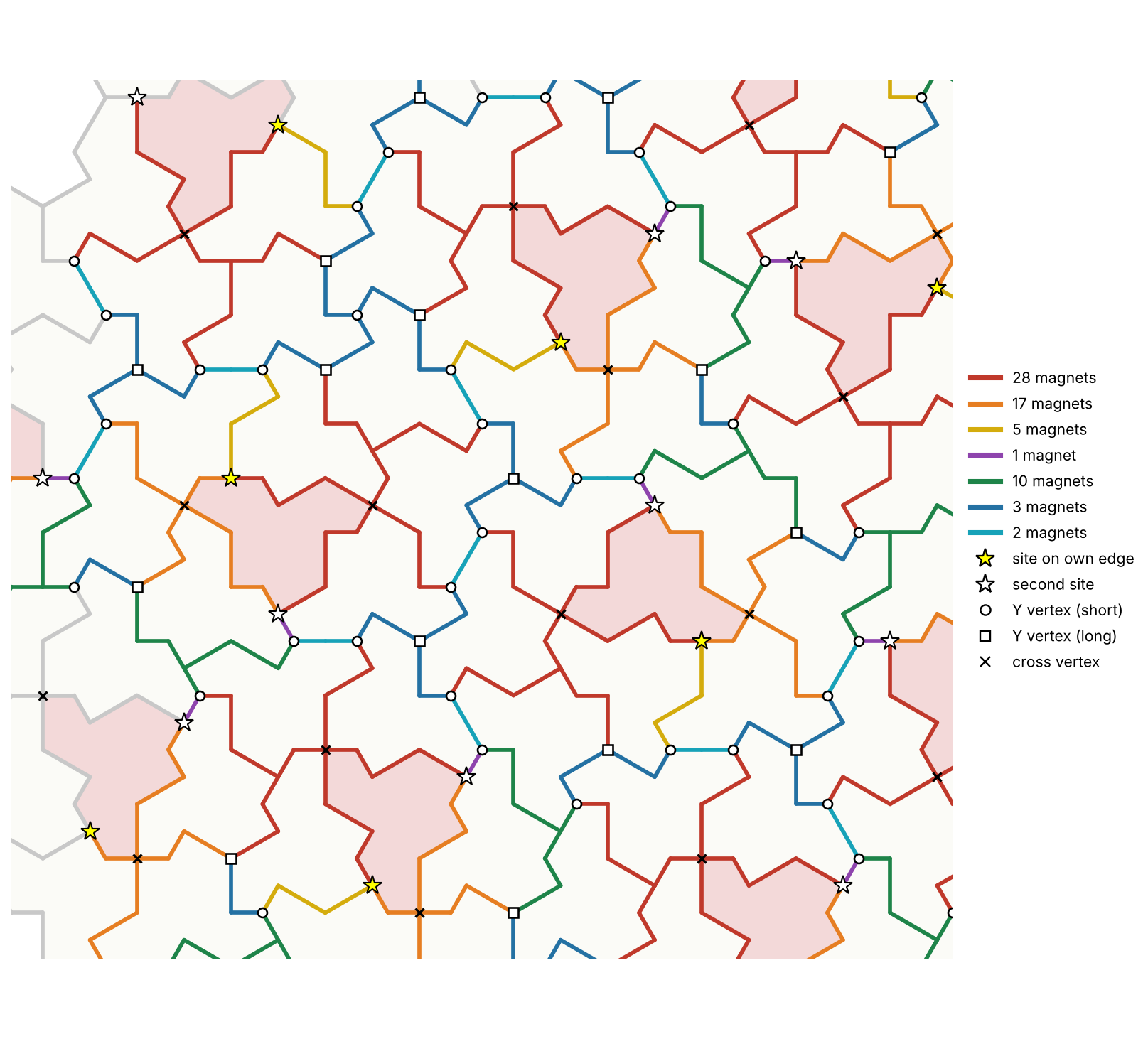}
\caption{Rigid groups in a patch of the hat tiling (antihats shaded). Around each antihat
the groups A (28 magnets), B (17), D (5) and G (1) form a unit of 51 magnets; the yellow
star marks the vertex $o$ and the white star the vertex $n$, the two T vertices at which
the excitation of the antihat can sit. The border groups of 10, 3 and 2 magnets join the
Y vertices (circles and squares).}
\label{fig:clusters}
\end{figure}

We generated patches of the hat tiling by the substitution of the four metatiles H, T, P
and F of Ref.~\cite{hat}, with exact integer coordinates on the triangular lattice, and
verified each patch as a tiling: every inner edge belongs to two tiles with opposite
orientations, the boundary is a single cycle, the areas add up, and the Euler
characteristic is one. We denote by $X_k$ the supertile of type $X$ and level $k$; the
largest used here, H$_5$, has 54\,289 tiles. On these patches we find the following.
\begin{enumerate}\setlength{\itemsep}{1pt}
\item The rules of the bends and crosses alone are compatible.
\item If every T vertex is also required to be in its ground level, the rules contain
exactly one contradiction per antihat, apart from antihats cut by the rim of the patch,
and none elsewhere.
\item Each contradiction is removed by exciting one T vertex, and only two T vertices can
play this part for a given antihat. Both lie on its outline: one, which we denote $o$, is
the midpoint of its own pair of collinear short edges; the other, which we denote $n$, is
the midpoint of the collinear pair of a neighbouring tile. In a search in which every T vertex of the supertile H$_2$ (169 tiles, 22 antihats) was left
free, the minimal number of excited T vertices is 20, the number of contradictions in the
patch, two antihats of H$_2$ being cut by its rim. The T vertices that are excited in at least
one ground state are 40 of the 80, twice the number of contradictions, and all of them lie on
the outlines of antihats.
\end{enumerate}
When all T vertices other than $o$ and $n$ are in their ground level, the edges around an
antihat form four rigid groups, which we denote A, B, D and G, of 28, 17, 5 and 1 magnets
(Fig.~\ref{fig:clusters}). The arms of $o$ belong to A and B and its stem to D; the arms of
$n$ belong to B and G and its stem to A. All other edges belong to rigid groups of 10, 3
and 2 magnets, which we call border groups.

\section{The antihat as a triangle}\label{sec:triangle}

For a leg $\ell$ of a vertex, that is, an edge ending at the vertex, we write $s_\ell=+1$ if
the moment on $\ell$ points towards the vertex and $s_\ell=-1$ otherwise. In its ground
level a T vertex has $s_{\rm arm,1}=s_{\rm arm,2}=-s_{\rm stem}$, in its first excited level
$s_{\rm arm,1}=-s_{\rm arm,2}$, and at its top level $s_{\rm arm,1}=s_{\rm arm,2}=s_{\rm stem}$.
Because A and B are rigid groups, the legs of A at $o$ and at $n$ obey $s_{A,n}=\alpha\,s_{A,o}$,
and the legs of B obey $s_{B,n}=\beta\,s_{B,o}$, with signs $\alpha,\beta\in\{\pm1\}$ fixed by
the bends, crosses and T vertices inside the two groups.

\begin{proposition}\label{prop:triangle}
Suppose that $\beta=\alpha$. Then the vertices $o$ and $n$ cannot both be in their ground
level, and the states of the groups A, B, D and G in which exactly one of the two vertices is
excited and neither is at its top level are exactly the states in which $o$ is not at its top
level and $s_{G,n}=-s_{A,n}$.
\end{proposition}

\begin{proof}
If both vertices were in their ground level, then $s_{A,o}=s_{B,o}$ at $o$ and
$s_{B,n}=s_{G,n}=-s_{A,n}$ at $n$, so that $\beta s_{B,o}=-\alpha s_{A,o}=-\alpha s_{B,o}$ and
$\beta=-\alpha$, which is excluded. Consider now the two admissible cases. If $o$ is excited
and $n$ in its ground level, $o$ is not at its top level and the ground level of $n$ gives
$s_{G,n}=-s_{A,n}$. If $o$ is in its ground level and $n$ excited, then $s_{A,o}=s_{B,o}$, so
$s_{B,n}=\beta s_{B,o}=\alpha s_{A,o}=s_{A,n}$, and the excited level of $n$ gives
$s_{G,n}=-s_{B,n}=-s_{A,n}$. Conversely, let $o$ not be at its top level and
$s_{G,n}=-s_{A,n}$. If $o$ is in its ground level, $s_{B,n}=s_{A,n}$ as before, so
$s_{G,n}=-s_{B,n}$: the arms of $n$ are head to tail and $n$ is excited. If $o$ is excited,
$s_{A,o}=-s_{B,o}$, so $s_{B,n}=\beta s_{B,o}=-\alpha s_{A,o}=-s_{A,n}=s_{G,n}$: the arms of $n$
point the same way and its stem the other way, so $n$ is in its ground level. In both cases
exactly one vertex is excited and neither is at its top level.
\end{proof}

The hypothesis $\beta=\alpha$ is the frustration of the loop of Section~\ref{sec:loop}. It holds for all the 147 antihats of the supertile H$_3$ and all the 98 antihats of F$_3$, for 20
of the 22 antihats of H$_2$, for 83 of the 84 of P$_3$ and for 1\,007 of the 1\,009 of H$_4$; the
outline of each exception touches the rim of the patch. We have also checked
Proposition~\ref{prop:triangle} by enumerating the 16 states of A, B, D and G for every
frustrated antihat of these five supertiles.

The proposition has two consequences. The first is that in every ground state the single
magnet of G is locked to A, through $s_{G,n}=-s_{A,n}$: G is a frozen part of A, which then
has 29 magnets. The second is that the only remaining condition on the antihat is that $o$
is not at its top level, that is, that its three moments neither all point in nor all point
out. This is the condition that a Y vertex imposes on its three legs. Writing
\begin{equation}
\NAE(s_1,s_2,s_3)=\begin{cases}0,& s_1=s_2=s_3,\\ 1,&\text{otherwise,}\end{cases}
\end{equation}
for the not-all-equal function, the antihat contributes the factor
$\NAE(s_{A,o},s_{B,o},s_{D,o})$, which allows six of the eight states of its three groups:
two in which $o$ is in its ground level, so that the excitation sits at $n$, and four in
which $o$ is excited and D is free. These are the states 1, 2a and 2b of the 51-spin
antihat cluster of Ref.~\cite{wang}, with their reversals; the position $o$ is the doubly
degenerate one.

\begin{figure}[!htb]
\centering
\includegraphics[width=\textwidth]{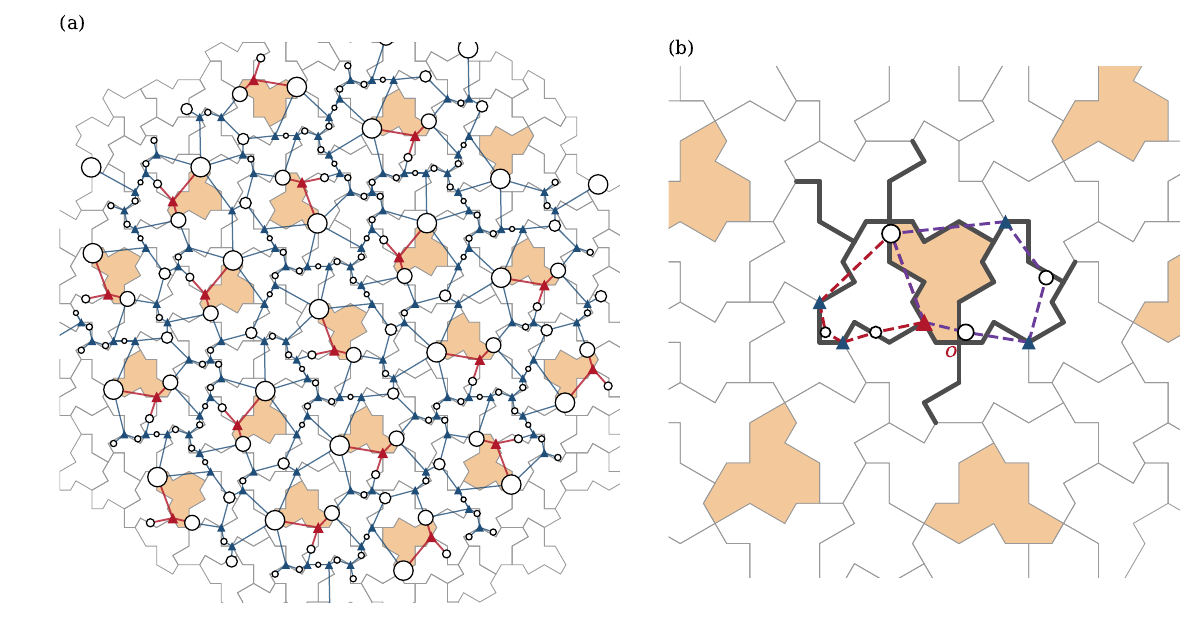}
\caption{(a) The reduced network at the centre of the supertile H$_4$ (antihats shaded). Every
rigid group is drawn as a disc at the centroid of its edges, with area proportional to its number
of magnets, and every triangle as a marker at its vertex, joined to the groups of its three legs:
blue for the Y vertices and red for the vertices $o$ of the antihats. (b) One antihat, with the two
loops of the network that pass through its triangle and through two Y vertices (dashed red and
purple lines); the edges of the groups that these loops pass through are drawn thick.}
\label{fig:network}
\end{figure}

The ground states are therefore described as follows. Every rigid group $g$, with G merged
into A, carries a variable $X_g=\pm1$, and every leg $\ell$ of the group has
$s_\ell=c_\ell X_g$ with a fixed sign $c_\ell$. Every Y vertex and every vertex $o$ is a
\emph{triangle} $t$, with the factor $\NAE(s_\ell:\ell\in t)$. The number of ground states is
\begin{equation}
W=\sum_{\{X_g\}}\ \prod_{t}\NAE\bigl(c_\ell X_{g(\ell)}:\ell\in t\bigr).
\label{eq:W}
\end{equation}
Since $\NAE(s_1,s_2,s_3)$ is the zero-temperature limit of the Boltzmann weight
$e^{-\beta J(s_1s_2+s_1s_3+s_2s_3)}$ normalised by its maximum, with $J>0$,
Eq.~\eqref{eq:W} counts the ground states of an Ising antiferromagnet on a network of
triangles, with couplings $Jc_\ell c_{\ell'}$ between the groups of each triangle. The
network is planar, because it is obtained from the medial graph of the tiling by contracting
connected subgraphs. Every triangle is frustrated, and distinct triangles share groups, as in
the kagome antiferromagnet; unlike the kagome case, a group can belong to up to five
triangles. Figure~\ref{fig:network}a shows the network on a patch of the tiling.

\section{Frequencies and the Pauling formula}\label{sec:freq}

The frequencies per tile of all the elements of the network follow from counting corners.
The eight kites of a hat contribute $60^\circ$ each at hexagon centres, $120^\circ$ each at
hexagon vertices and $2\times90^\circ$ each at edge midpoints. From the outline of the hat,
its corners are: at hexagon centres, one of $240^\circ$ and two of $120^\circ$; at hexagon
vertices, three of $120^\circ$ and one of $240^\circ$, with one further hexagon vertex in
its interior; at edge midpoints, four of $90^\circ$, two of $270^\circ$ and the $180^\circ$
point between its collinear short edges, with one further midpoint in its interior.

Around a hexagon centre the corners are either $120^\circ+120^\circ+120^\circ$, a long Y
vertex, or $240^\circ+120^\circ$, a bend. Each tile supplies one corner of $240^\circ$ there,
so there is one such bend per tile, and the remaining $120^\circ$ corners, one per tile, form
long Y vertices in threes: their frequency is $n_{\rm YL}=1/3$. The same argument at hexagon
vertices gives one bend per tile and $n_{\rm YS}=2/3$ for the short Y vertices. Around an edge
midpoint the possibilities are four corners of $90^\circ$ (a cross),
$180^\circ+90^\circ+90^\circ$ (a T vertex), $180^\circ+180^\circ$ (a straight bend) and
$270^\circ+90^\circ$ (a bend). Counting the corners of $270^\circ$, $180^\circ$ and
$90^\circ$ per tile gives two bends of the last kind, $n_{\rm T}+2n_{\rm straight}=1$ and
$2+2n_{\rm T}+4n_{\rm cross}=4$. \new{On the patches the crosses number two per antihat, apart from the few removed by the rim
(294 for the 147 antihats of H$_3$ and 13\,824 for the 6\,912 of H$_5$), so that}
$n_{\rm cross}=2f$, whence
\begin{equation}
n_{\rm YS}=\tfrac23,\qquad n_{\rm YL}=\tfrac13,\qquad n_{\rm T}=1-4f,\qquad
n_{\rm cross}=2f,\qquad n_{\rm bend}=4+2f .
\end{equation}
There is exactly one Y vertex per tile, and the total of six vertices per tile agrees with
Euler's relation for a tiling with seven edges per tile.

The border groups are counted in the same way. A Y vertex has three legs, so there are one
long-Y leg and two short-Y legs per tile. The groups of an antihat occupy two long-Y legs (one
each for A and B) and five short-Y legs (two for A, one each for B, D and G). The border group
of 10 magnets has one long-Y and two short-Y legs, that of 3 magnets one of each, and that of 2
magnets two short-Y legs. Writing $n_{10}$, $n_3$ and $n_2$ for their frequencies, the balance
of long-Y legs, short-Y legs and magnets reads
\begin{equation}
2f+n_{10}+n_3=1,\qquad 5f+2n_{10}+n_3+2n_2=2,\qquad 51f+10n_{10}+3n_3+2n_2=10,
\end{equation}
with the solution
\begin{equation}
n_{10}=1-7f,\qquad n_3=5f,\qquad n_2=2f,\qquad n_{10}+n_3+n_2=1 .
\end{equation}
There is exactly one border group per tile. These frequencies agree with direct counts in the
interior of a patch of 7\,921 tiles to within the sampling error of \new{a few} per cent, and no
other kind of rigid group occurs there.

Per tile, the network of Eq.~\eqref{eq:W} therefore has $1+3f$ group variables (one border
group, and A, B and D for each antihat) and $1+f$ triangles (one Y vertex, and $o$ for each
antihat). Pauling's estimate~\cite{pauling} treats the triangles as statistically
independent: each allows a fraction $\tfrac34$ of the states of its three legs. Hence
\begin{equation}
W_{\rm P}=\Bigl[2^{\,1+3f}\bigl(\tfrac34\bigr)^{1+f}\Bigr]^{N_{\rm h}}
=\Bigl[\tfrac32\cdot6^{\,f}\Bigr]^{N_{\rm h}}
\end{equation}
for $N_{\rm h}$ tiles, and, with ten magnets per tile,
\begin{equation}
\frac{S_{\rm P}}{N\kB}=\frac{1}{10}\Bigl[\ln\frac32+\frac{3-\sqrt5}{6}\,\ln 6\Bigr]=0.063360 .
\label{eq:pauling}
\end{equation}
Each tile contributes a factor $2\times\tfrac34$, from its border group and its Y vertex, and
each antihat a factor $2^3\times\tfrac34=6$, the number of states of its unit.

\section{Exact evaluation by the Kac--Ward determinant}\label{sec:kw}

\subsection{Decorated stars}

The sum~\eqref{eq:W} can be written as a sum over even subgraphs of a planar graph, which a
determinant evaluates. Two identities are needed. For $s_1,s_2,s_3\in\{\pm1\}$,
\begin{equation}
\sum_{\sigma=\pm1}\prod_{k=1}^{3}\Bigl(1+\frac{i}{\sqrt3}\,\sigma s_k\Bigr)
=2\Bigl[1+\Bigl(\frac{i}{\sqrt3}\Bigr)^{2}(s_1s_2+s_1s_3+s_2s_3)\Bigr]
=2\Bigl[1-\frac{s_1s_2+s_1s_3+s_2s_3}{3}\Bigr],
\end{equation}
since the terms odd in $\sigma$ cancel. The bracket vanishes when $s_1=s_2=s_3$ and equals
$\tfrac43$ otherwise, so that
\begin{equation}
\NAE(s_1,s_2,s_3)=\frac38\sum_{\sigma=\pm1}\prod_{k=1}^{3}\Bigl(1+\frac{i}{\sqrt3}\,\sigma s_k\Bigr).
\label{eq:naestar}
\end{equation}
Similarly, a rule requiring $s_k=\eta_k\sigma$ for all legs $k=1,\dots,m$ of a vertex and some
$\sigma$, with fixed $\eta_k=\pm1$, has the indicator
$2^{-m}\sum_{\sigma}\prod_k(1+\eta_k\sigma s_k)$, because each factor is 2 or 0. This covers
the bend ($m=2$, $\eta=(1,-1)$), the cross ($\eta=+1$ on the short arms and $-1$ on the long
ones), the T vertex in its ground level ($\eta=+1$ on the arms, $-1$ on the stem) and the lock
$s_{G,n}=-s_{A,n}$ at the vertex $n$ ($m=2$). Every vertex rule is thus a \emph{star}: an
auxiliary spin $\sigma_v$ at the vertex, joined to the edge variables of its legs with weights
$\tau_\ell=c_\ell\eta_\ell$ or $\tau_\ell=ic_\ell/\sqrt3$, and a prefactor $p_v$ equal to
$\tfrac14$, $\tfrac1{16}$, $\tfrac18$ or $\tfrac38$. Here $c_\ell=\pm1$ relates $s_\ell$ to a
fixed orientation $x_e$ of the edge, $s_\ell=c_\ell x_e$. Vertices on the rim of a patch carry
no star and impose nothing.

Each edge variable $x_e$ appears in at most two stars, one at each end, and
$\sum_{x=\pm1}(1+\tau\sigma x)(1+\tau'\sigma' x)=2(1+\tau\tau'\sigma\sigma')$. Summing over all
edge variables and then over the auxiliary spins gives
\begin{equation}
W=\Bigl(\prod_v p_v\Bigr)\,2^{\,N_{\rm e}+N_{\rm v}}\;Z_{\rm even}(G_*,w),\qquad
Z_{\rm even}(G_*,w)=\sum_{\Gamma}\prod_{e\in\Gamma}w_e ,
\label{eq:Weven}
\end{equation}
where $N_{\rm e}$ is the number of edges of the patch, $N_{\rm v}$ the number of stars, $G_*$
the graph formed by the edges that carry a leg at both ends, $w_e=\tau_\ell\tau_{\ell'}$ the
product of the two leg weights of the edge $e$, and the sum runs over the subgraphs $\Gamma$ of
$G_*$ in which every vertex has even degree.

\subsection{The Kac--Ward formula}

For a planar graph drawn with straight edges, Kac and Ward~\cite{kacward} expressed the
generating function of even subgraphs as a determinant; the formula was proved in general by
Dolbilin \emph{et al.}~\cite{dolbilin} and extended by Cimasoni~\cite{cimasoni}. Let every edge of $G_*$ be
taken in both directions, and define the matrix $\Lambda$ indexed by directed edges, with
$\Lambda_{ee'}=w_{e'}\exp\bigl(\tfrac{i}{2}\vartheta(e,e')\bigr)$ when $e'$ starts where $e$
ends and is not the reverse of $e$, and $\Lambda_{ee'}=0$ otherwise. Here
$\vartheta(e,e')\in(-\pi,\pi)$ is the angle by which the direction turns from $e$ to $e'$. Then
\begin{equation}
Z_{\rm even}(G_*,w)^{2}=\det(I-\Lambda).
\label{eq:kw}
\end{equation}
The identity is algebraic in the weights, so complex weights such as $i/\sqrt3$ are
admissible, and the edges of the tiling are straight segments. Since $W>0$, the determinant is
real and positive, and $\ln W$ follows from $\tfrac12\ln\det(I-\Lambda)$ through
Eq.~\eqref{eq:Weven}. The matrix has two rows per edge of $G_*$, close to 14 per tile in the
interior of a patch, and is sparse; we compute $\ln|\det|$ from a sparse LU factorisation, and
the phase of the determinant, which must vanish, serves as a check (its absolute value is \new{below $10^{-10}$} for all the supertiles considered here).

We have tested Eq.~\eqref{eq:kw} on random planar graphs with complex weights against direct
enumeration of even subgraphs (relative error below $10^{-14}$), and the whole construction
against exact integer counts of the ground states. These were obtained for every supertile up
to F$_3$ (770 tiles) by summing over the group variables one at a time, keeping for every state
of the remaining neighbours the minimal number of excitations and the number of ways of
reaching it. The two values of $\ln W$ agree to better than $10^{-10}$ in every case.

\subsection{Supertiles and the bulk entropy}

Table~\ref{tab:counts} lists $\ln W$ for the supertiles of levels 1 to 5 with a free rim,
together with the Pauling count $\ln W_{\rm P}$ of the same patch,
$\ln W_{\rm P}=N_{\rm g}\ln2+N_{\rm t}\ln\tfrac34$ with $N_{\rm g}$ groups and $N_{\rm t}$
triangles, and their difference $\Delta=\ln W-\ln W_{\rm P}$. The supertile T$_k$ consists of a
single H$_{k-1}$ and is omitted. The largest determinant, for H$_5$, has order about
$7.3\times10^{5}$ and takes six minutes on a personal computer.

\begin{table}[!htb]
\centering
\caption{Number of ground states $W$ of the supertiles with a free rim, computed with the
Kac--Ward determinant, Pauling count $W_{\rm P}$ of the same patch, and
$\Delta=\ln W-\ln W_{\rm P}$. The subscript is the substitution level; ``rim'' is the number of
vertices on the boundary.}
\label{tab:counts}
\smallskip
\begin{tabular}{lrrrrrr}
\toprule
 & tiles & rim & $\ln W$ & $\ln W_{\rm P}$ & $\Delta$ & $10^3\,\Delta$ per tile \\
\midrule
P$_1$ & 14 & 64 & 48.350404 & 48.350404 & $0$ & $0$ \\
F$_1$ & 16 & 70 & 53.607899 & 53.607899 & $0$ & $0$ \\
H$_1$ & 25 & 78 & 65.197262 & 65.287169 & $-0.089907$ & $-3.5963$ \\
P$_2$ & 96 & 216 & 192.378022 & 192.762671 & $-0.384649$ & $-4.0068$ \\
F$_2$ & 112 & 250 & 222.268913 & 222.751450 & $-0.482537$ & $-4.3084$ \\
H$_2$ & 169 & 258 & 261.012870 & 262.040913 & $-1.028042$ & $-6.0831$ \\
P$_3$ & 658 & 784 & 880.569280 & 884.673685 & $-4.104404$ & $-6.2377$ \\
F$_3$ & 770 & 922 & 1032.971603 & 1037.732054 & $-4.760451$ & $-6.1824$ \\
H$_3$ & 1156 & 930 & 1280.631749 & 1288.276124 & $-7.644375$ & $-6.6128$ \\
P$_4$ & 4510 & 2904 & 4550.985673 & 4582.358774 & $-31.373101$ & $-6.9563$ \\
F$_4$ & 5280 & 3430 & 5344.432475 & 5381.233357 & $-36.800882$ & $-6.9699$ \\
H$_4$ & 7921 & 3438 & 7000.616222 & 7057.733525 & $-57.117303$ & $-7.2109$ \\
P$_5$ & 30912 & 10816 & 25766.530139 & 25992.415790 & $-225.885651$ & $-7.3074$ \\
F$_5$ & 36192 & 12790 & 30242.050800 & 30506.405307 & $-264.354507$ & $-7.3042$ \\
H$_5$ & 54289 & 12798 & 41575.818794 & 41978.559510 & $-402.740716$ & $-7.4185$ \\
\bottomrule
\end{tabular}
\end{table}

\begin{figure}[!htb]
\centering
\includegraphics[width=\textwidth]{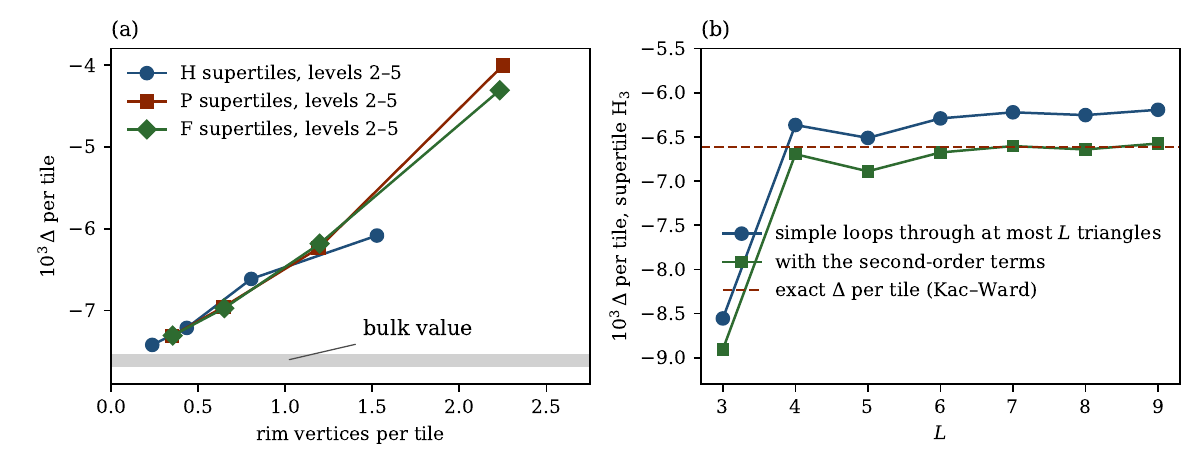}
\caption{(a) $\Delta=\ln W-\ln W_{\rm P}$ per tile for the supertiles of levels 2 to 5,
against the number of rim vertices per tile; the band is the bulk value $\delta$ of
Eq.~\eqref{eq:result}. (b) For the supertile H$_3$, the sum of the weights of simple loops through at most $L$
triangles (circles), the same sum with the second-order terms of Eq.~\eqref{eq:second}
(squares), and the exact $\Delta$ per tile of the same patch (dashed line).}
\label{fig:convergence}
\end{figure}

The Pauling count is exact for the smallest supertiles and overestimates $W$ for all the
others. Since the rim of a patch is free, $\Delta$ per tile approaches its bulk value $\delta$
as the rim becomes a smaller fraction of the patch (Fig.~\ref{fig:convergence}a). To extract
$\delta$ we use the hierarchy. A supertile $X$ of level $k$ is the union of supertiles of level
$k-1$, and we define its weight as
\begin{equation}
w(X)=\Delta(X)-\sum_{Y\subset X}\Delta(Y),
\end{equation}
the sum running over its children. The weight measures the correlations that appear only when
the children are joined. Since every supertile is the child of exactly one supertile of the
next level,
\begin{equation}
\delta=\sum_{k\ge1}\ \sum_{X\in\{\rm H,P,F\}}\nu_k(X)\,w_k(X),
\end{equation}
where $\nu_k(X)$ is the number of supertiles of type $X$ and level $k$ per tile, given by the
Perron vector of the substitution matrix divided by $\varphi^{4k}$. The number of H metatiles
per tile at level zero equals $f$, since each carries one antihat. The weights of T supertiles
vanish. Table~\ref{tab:weights} gives the weights and the contribution of each level.

\begin{table}[!htb]
\centering
\caption{Weights of the supertile expansion and contribution $\sum_X\nu_k(X)w_k(X)$ of each
level to $\delta$, with the ratio to the contribution of the previous level.}
\label{tab:weights}
\smallskip
\begin{tabular}{crrrrc}
\toprule
level $k$ & $w(\mathrm H_k)$ & $w(\mathrm P_k)$ & $w(\mathrm F_k)$ & $10^3\times$ contribution & ratio \\
\midrule
1 & $-0.089907$ & $0$ & $0$ & $-1.6701$ & -- \\
2 & $-0.758322$ & $-0.204836$ & $-0.302723$ & $-3.3885$ & 2.029 \\
3 & $-1.868781$ & $-0.698596$ & $-0.872105$ & $-1.3297$ & 0.392 \\
4 & $-6.561569$ & $-2.459045$ & $-3.126376$ & $-0.6857$ & 0.516 \\
5 & $-19.222484$ & $-6.676180$ & $-8.344154$ & $-0.2821$ & 0.411 \\
\bottomrule
\end{tabular}
\end{table}

Levels 1 to 5 contribute $-0.0073561$ per tile. The contributions of levels 3, 4 and 5 decrease
by factors between 0.39 and 0.52 per level. A weight measures correlations across the
interfaces between children. If these correlations grow with the linear size of a supertile,
which grows by $\varphi^2$ per level, the contribution of a level is $\varphi^2/\varphi^4=0.382$
times that of the previous one, since the number of supertiles per tile decreases by $\varphi^4$
per level. If they grow with the number of vertices on the rim, which grows by a factor \new{of at most} 3.729
from level 4 to level 5, the ratio is $3.729/\varphi^4=0.544$. The observed ratios lie between
these two values, and we assume that the ratios of all the levels beyond the fifth do as well.
Summing the two geometric series that start from the contribution of level 5 gives a remainder
between $-0.000337$ and $-0.000174$ per tile. Altogether
\begin{equation}
\delta=-0.00761(8)\ \text{per tile},\qquad
\frac{S}{N\kB}=0.063360-0.000761=0.06260(1).
\label{eq:result}
\end{equation}
A straight line through the values of $\Delta$ per tile of the three supertiles of level 5,
plotted against the rim length per tile, gives an intercept $-0.00765$, within this range. The
first two digits of Eq.~\eqref{eq:result} come from the closed formula~\eqref{eq:pauling}; the
correction is exact through the supertiles of level 5, and the uncertainty in the last digit
is that of the remainder.

\section{Loop expansion}\label{sec:loops}

The not-all-equal function has the expansion
$\NAE(s_1,s_2,s_3)=\tfrac34\bigl[1-\tfrac13(s_1s_2+s_1s_3+s_2s_3)\bigr]$, which follows from
the values $0$ and $\tfrac34\cdot\tfrac43=1$ of the bracket. Inserting it into
Eq.~\eqref{eq:W}, expanding the product over triangles and summing over the group variables,
only the terms in which every $X_g$ appears an even number of times survive:
\begin{equation}
\frac{W}{W_{\rm P}}=\sum_{\Gamma}\ \prod_{(\ell,\ell')\in\Gamma}\Bigl(-\frac{c_\ell c_{\ell'}}{3}\Bigr).
\label{eq:loopsum}
\end{equation}
Here $\Gamma$ runs over the sets of pairs of legs that contain at most one pair from each
triangle and meet every group an even number of times. The empty set gives the Pauling count.
The simplest nonempty terms are simple loops: sequences of distinct triangles
$t_1,\dots,t_L$ and distinct groups $g_1,\dots,g_L$ such that $t_k$ has legs in $g_k$ and in
$g_{k+1}$, with $g_{L+1}=g_1$. Collecting the signs $c_\ell$ by groups instead of by triangles,
a simple loop weighs
\begin{equation}
w=\prod_{k=1}^{L}\Bigl(-\frac{c_\ell c_{\ell'}}{3}\Bigr)
=3^{-L}\prod_{\text{groups}}\bigl(-c_{\ell_{\rm in}}c_{\ell_{\rm out}}\bigr)
=3^{-L}(-1)^{n_{\rm nc}},
\end{equation}
where $\ell_{\rm in}$ and $\ell_{\rm out}$ are the legs by which the loop enters and leaves a
group, and $n_{\rm nc}$ is the number of groups for which $c_{\ell_{\rm in}}c_{\ell_{\rm out}}=+1$.
A traversal with $c_{\ell_{\rm in}}c_{\ell_{\rm out}}=-1$ conducts: in every state of the group,
the moment at one leg points towards its triangle and the moment at the other points away from
it, so that the magnetic flux passes through the group. Along a path inside a group, bends,
turns between a short and a long arm of a cross, turns between an arm and the stem of a T
vertex, and the lock at $n$ preserve conduction, while turns between two arms of the same kind
at a cross or at a T vertex reverse it. The sign of a loop is therefore the parity of the number
of such same-kind turns along its path.

In kagome ice, in which the moments lie on the edges of the honeycomb lattice and obey the
not-all-equal rule at its vertices, and which is equivalent to the kagome antiferromagnet, every
moment is a group of its own with two legs, every traversal conducts, and all simple loops are
positive, in agreement with the fact that the Pauling value lies below the exact one~\cite{kano}. In the monotile spin ice the shortest loops pass through three triangles, and they are of two
kinds. Every antihat triangle lies on exactly two of them, both negative: this holds for each of the 632 antihats of H$_4$ whose vertex $o$ lies at a distance of at least $15a$ from its rim. The others join
three Y vertices and have either sign. Table~\ref{tab:loops} lists the simple loops through at
most five triangles whose centroids lie in a disc of radius $60a$ about the centre of H$_4$, a
sample of 818 tiles and 106 antihats, classified in this way. In the bulk the two loops attached
to each antihat contribute exactly $-2f/27=-0.00943$ per tile, and the loops that join Y
vertices only add a small negative amount, so that loops through three triangles give $-0.0103$
per tile. Through the sign rule, the turns at the T vertices and crosses that surround the
antihats make this leading correction negative, and the Pauling formula an overestimate. Loops
through four triangles, mostly positive and joining Y vertices only, bring the sum to $-0.00764$,
and loops through five triangles to $-0.00758$.

\begin{table}[!htb]
\centering
\caption{Simple loops through $L$ triangles with centroids in a disc of radius $60a$ about the
centre of H$_4$ (818 tiles, 106 antihats), by sign and by whether they pass through the triangle
$o$ of an antihat, and the contribution $\sum_{\rm loops}(\pm3^{-L})$ per tile to $\Delta$.}
\label{tab:loops}
\smallskip
\begin{tabular}{crrrrrr}
\toprule
 & \multicolumn{2}{c}{through an antihat} & \multicolumn{2}{c}{Y vertices only} & & \\
\cmidrule(lr){2-3}\cmidrule(lr){4-5}
$L$ & negative & positive & negative & positive & $10^3\times$ contribution & cumulative \\
\midrule
3 & 211 & 0 & 28 & 12 & $-10.278$ & $-10.278$ \\
4 & 16 & 0 & 42 & 233 & $+2.641$ & $-7.637$ \\
5 & 182 & 127 & 42 & 108 & $+0.055$ & $-7.581$ \\
\bottomrule
\end{tabular}
\end{table}

The closeness of the last value to $\delta=-0.00761$ should not be read as convergence of the
series of simple loops, which omits the terms of Eq.~\eqref{eq:loopsum} that are not simple
loops. The supertile H$_3$, for which the exact value is available for the same patch, shows
this. Figure~\ref{fig:convergence}b compares the partial sums of the weights of simple loops on H$_3$
with the exact value of $\Delta$ per tile of that patch. Loops through three triangles alone give $-0.0086$ per tile, loops through
four triangles bring the sum to $-0.0064$, and the sum over simple loops through at most nine
triangles is $-0.0062$, against the exact $-0.0066$. Longer simple loops do not close this gap, because the sum of simple loops is only a part of
$\ln(W/W_{\rm P})$.

The rest is supplied by the cluster expansion, the expansion of the logarithm of a sum over sets
of mutually excluding objects, which goes back to Mayer's theory of imperfect gases and is
formulated for abstract objects of this kind in Ref.~\cite{kotecky}. Two pairs
of a term $\Gamma$ of Eq.~\eqref{eq:loopsum} are connected when their legs have a group in common,
and $\Gamma$ splits in a unique way into connected parts, any two of which have no group in
common. Conversely, every set of connected terms without common groups is a term of
Eq.~\eqref{eq:loopsum}, whose weight is the product of their weights. Writing $w_\gamma$ for the
weight of a connected term $\gamma$, we have $W/W_{\rm P}=1+\sum_\gamma w_\gamma+\sum' w_\gamma
w_{\gamma'}+\dots$, where $\sum'$ runs over the pairs without a common group, and, since
$\tfrac12(\sum_\gamma w_\gamma)^2=\tfrac12\sum_\gamma w_\gamma^2+\sum_{\gamma<\gamma'}w_\gamma
w_{\gamma'}$,
\begin{equation}
\ln\frac{W}{W_{\rm P}}=\sum_\gamma w_\gamma-\frac12\sum_\gamma w_\gamma^{2}
-\sum_{\gamma\sim\gamma'}w_\gamma w_{\gamma'}+\dots,
\label{eq:cluster}
\end{equation}
where $\gamma\sim\gamma'$ denotes the pairs of distinct connected terms that have a group in
common, and the dots stand for products of three or more weights. The connected terms are the
simple loops and the unions of loops that meet at groups. If two loops share one group and no
triangle, their union is a connected term of weight $w_\gamma w_{\gamma'}$, which cancels their
product in the last sum of Eq.~\eqref{eq:cluster}. If they share a triangle, they cannot both be parts of one term, since a term contains at most
one pair from each triangle, and the product remains. Two loops with two or more groups and no
triangle in common do not cancel in this way either, but their products are negligible: on
H$_3$, for the loops through at most eight triangles, they add up to $-2\times10^{-6}$ for the
whole patch, and we leave them out.
To second order in the weights of the loops,
\begin{equation}
\ln\frac{W}{W_{\rm P}}\simeq\sum_{\rm loops}w-\frac12\sum_{\rm loops}w^{2}
-\sum_{\substack{\text{pairs of loops}\\ \text{sharing a triangle}}}w\,w' .
\label{eq:second}
\end{equation}
The supertile H$_1$ has 67 simple loops; their sum is $-0.0851$, Eq.~\eqref{eq:second} gives
$-0.0897$, and the exact value of Table~\ref{tab:counts} is $-0.0899$. For P$_2$ and F$_2$, with
the loops through at most twelve triangles, the first sum gives $-0.3696$ and $-0.4642$,
Eq.~\eqref{eq:second} gives $-0.3842$ and $-0.4819$, and the exact values are $-0.3846$ and
$-0.4825$. The second-order terms thus remove all but a few per cent of the gap left by the simple
loops. On H$_3$, Eq.~\eqref{eq:second} with the loops through at most 6, 7, 8 and 9 triangles
gives $-0.00668$, $-0.00660$, $-0.00664$ and $-0.00658$ per tile, values that oscillate about the
exact $-0.00661$ within 1\% (Fig.~\ref{fig:convergence}b). Adding terms therefore improves the
estimate only if all the terms of a given order are included, and it does so slowly and not
monotonically.

Equation~\eqref{eq:loopsum} is the high-temperature expansion of the antiferromagnetic triangle
model evaluated at zero temperature. Replacing $\tfrac13$ by $\tfrac{u}{3}$ in every factor, the
weight of a triangle becomes $1-u$ in its two forbidden states and $1+\tfrac{u}{3}$ in its six
allowed ones, which for $0\le u<1$ is the Boltzmann weight of the triangle at a finite
temperature, with $e^{-4\beta J}=(1-u)/(1+u/3)$; the value $u=1$ is the zero-temperature limit.
The ratio $P(u)=W(u)/W_{\rm P}$ is a polynomial in $u$, and the loop expansion of $\ln P$
converges at $u=1$ if $P$ has no zeros in the closed unit disc. Equation~\eqref{eq:kw} gives
$P(u)^2$ as a ratio of determinants, and counting the winding of its phase along circles
$|u|=\rho$, sampled finely enough that the phase changes by less than 0.5 radian between
successive points, we find no zero in $|u|\le1.3$ for H$_2$ (169 tiles) and none in
$|u|\le1.2$ for P$_3$ (658 tiles), while there are 2 and \new{6} zeros, respectively, in $|u|<1.5$.
For these patches the expansion therefore converges at the physical point, with a ratio of
roughly $1/1.2$ per triangle, which is why loops through many triangles still matter at the
level of $10^{-4}$ per tile and why the exact evaluation of Section~\ref{sec:kw} is needed for
the third digit of the entropy.

\section{Accuracy and sign of Pauling's estimate}\label{sec:pauling}

Table~\ref{tab:pauling} compares Pauling's estimate with the exact residual entropy for the
ice-type models in which the latter is known. For the two-in, two-out rule of water ice, of
pyrochlore spin ice and of square ice, the estimate is low by $1.1\%$~\cite{nagle} and
$6.0\%$~\cite{lieb}; for the kagome antiferromagnet it is low by $0.09\%$~\cite{kano}; for the
antiferromagnet on the triangular lattice, whose triangles share edges rather than corners, it
is low by $64\%$~\cite{wannier}. For the monotile spin ice it is high by $1.2\%$, an error
comparable in size to that for water ice but of the opposite sign. The independent-cluster
estimate of Ref.~\cite{wang}, $0.072\,\kB$, is high by $15\%$.

\begin{table}[!htb]
\centering
\caption{Pauling's estimate $S_{\rm P}$ and the exact residual entropy $S$, in units of $\kB$,
for ice-type models in which the exact value is known, with the relative error of the estimate.
NAE stands for the not-all-equal rule on the triangles.}
\label{tab:pauling}
\smallskip
\begin{tabular}{llllr}
\toprule
model & rule & $S_{\rm P}$ & $S$ & $(S_{\rm P}-S)/S$ \\
\midrule
kagome antiferromagnet, per spin & NAE, triangles share corners & 0.50136 & 0.50183~\cite{kano} & $-0.09\%$ \\
ice I$_{\rm h}$, per molecule & two in, two out & 0.40547 & 0.41002~\cite{nagle} & $-1.1\%$ \\
square ice, per vertex & two in, two out & 0.40547 & 0.43152~\cite{lieb} & $-6.0\%$ \\
triangular antiferromagnet, per spin & NAE, triangles share edges & 0.11778 & 0.32307~\cite{wannier} & $-64\%$ \\
monotile spin ice, per magnet & NAE and locks & 0.063360 & 0.06260 & $+1.2\%$ \\
\bottomrule
\end{tabular}
\end{table}

For the ice rule the sign is not accidental. On any graph with even degrees, the number of
orientations with as many arrows in as out at every vertex is bounded below by Pauling's
count, as shown by Lieb and Wu~\cite{liebwu} and by Schrijver~\cite{schrijver}. For
not-all-equal networks no bound of this generality holds, but Eq.~\eqref{eq:loopsum} gives a
simple sufficient condition.

\begin{proposition}\label{prop:lower}
Let every group of a network of the form~\eqref{eq:W} have at most two legs, and let every simple
loop of the network have positive weight. Then $W\ge W_{\rm P}$, with equality only if the network
contains no loop.
\end{proposition}

\begin{proof}
Consider a term $\Gamma$ of Eq.~\eqref{eq:loopsum}. Each triangle contributes at most one pair to
$\Gamma$, and each group appears in $\Gamma$ an even number of times; a group with at most two
legs therefore appears twice or not at all. Following the pairs of $\Gamma$ from group to group,
$\Gamma$ splits into simple loops with no triangle and no group in common, and its weight is the
product of their weights, which is positive. The empty set contributes 1, so that
$W/W_{\rm P}\ge1$, and every loop of the network contributes a strictly positive term of its own.
\end{proof}

Kagome ice satisfies both conditions: every spin is a group with two legs, and, as noted in
Section~\ref{sec:loops}, every traversal conducts, so that all loops are positive. Its shortest
loops surround the hexagons, one per three spins, and pass through six triangles, so that the
leading correction to Pauling's estimate is $\tfrac13\,3^{-6}=0.00046$ per spin, against the exact
difference $0.50183-0.50136=0.00047$. On the triangular lattice every spin belongs to six
triangles, and two triangles that share an edge form a positive loop through two triangles of
weight $\tfrac19$; this is why Pauling's estimate fails there. The monotile network violates both
conditions of Proposition~\ref{prop:lower}: its groups have up to five legs, and its shortest
loops, two per antihat, are negative. The exact count shows that the negative terms prevail,
$W<W_{\rm P}$, for every supertile beyond level one (Table~\ref{tab:counts}) and in the bulk.

In the monotile network the analogues of the hexagons are
the loops through three triangles. Those attached to the antihats, exactly two per antihat, each
of weight $-3^{-3}$, contribute $-2f/27$ per tile, and they turn Pauling's formula into the
closed estimate
\begin{equation}
\frac{S}{N\kB}\simeq\frac{1}{10}\Bigl[\ln\frac32+f\Bigl(\ln6-\frac{2}{27}\Bigr)\Bigr]=0.062417,
\label{eq:pauling3}
\end{equation}
which lies $0.29\%$ below the exact value, against $1.2\%$ above it for Pauling's formula. With
the densities of Table~\ref{tab:loops}, the loops through three triangles that join Y vertices
only bring the estimate to $0.062332$ ($-0.43\%$), and the loops through four triangles, most of
which are positive and join Y vertices only, to $0.062596$, within $0.01\%$ of the exact value.
This last agreement is partly fortuitous: the longer loops, whose sum is positive, and the
second-order terms of Eq.~\eqref{eq:second}, which are negative, are both neglected, and they
largely compensate in the bulk. On H$_3$, where the exact value of the same patch is known, the
same truncation is off by $3.7\%$ of the correction. Unlike the kagome case, where the loops next
to the hexagons pass through ten triangles, the monotile network has loops through any number of
triangles from three on, in numbers that grow roughly twofold with each additional triangle (311
loops through three triangles and 7\,748 through nine on H$_3$), so that further terms improve
the estimate slowly and not monotonically (Fig.~\ref{fig:convergence}b). Beyond
Eq.~\eqref{eq:pauling3}, the determinant of Section~\ref{sec:kw} is the efficient way to sum
them.

\section{Where the caged excitation sits}\label{sec:position}

If the antihat units were independent, the excitation would sit at the vertex $o$, the doubly
degenerate position in which the group D is free, in four of the six states of each unit, that
is, on two thirds of the antihats. The units are not independent: D also belongs to a Y vertex,
and the groups A and B are shared with the rest of the network, so the freedom gained by D is
partly paid for elsewhere. The share of antihats with the excitation at $o$, in the ensemble in
which all ground states are equally likely, follows from Eq.~\eqref{eq:kw} by giving the excited
level of each vertex $o$ a weight $\mu$ and differentiating $\ln W$ with respect to $\ln\mu$ at
$\mu=1$. The weighted factor of $o$ is again a star. Its coefficients are $c_0=(\tfrac12+\mu)/2$
for the constant term, $c_{12}=(\tfrac12-\mu)/2$ for the product of the two arms and $-\tfrac14$ for
each product of an arm and the stem, so that the arm weight is $a=(c_{12}/c_0)^{1/2}$, the stem
weight is $b=-1/(4c_0a)$ and the prefactor is $c_0/2$; at $\mu=1$ these reduce to
Eq.~\eqref{eq:naestar}. Giving a separate weight $\mu_i$ to each antihat $i$, the probability
$P_i=\partial\ln W/\partial\ln\mu_i$ at $\mu_i=1$ that its excitation sits at $o$ follows from a
single factorisation of $M=I-\Lambda$. A change of $\mu_i$ multiplies the weights of the three legs
of $o_i$ by factors $r(\mu_i)$, with $\mathrm d\ln r/\mathrm d\mu=\tfrac23$ for the arms and
$-\tfrac43$ for the stem at $\mu=1$. The columns of $M$ that carry these weights, two for each
leg whose edge belongs to $G_*$, then change as $e_c+r\,(M_c-e_c)$, where $M_c$ is the column and
$e_c$ the unit vector, so that
\begin{equation}
P_i=\frac23+\frac12\sum_{c}\bigl[1-(M^{-1})_{cc}\bigr]\,\frac{\mathrm d\ln r_c}{\mathrm d\mu},
\label{eq:share}
\end{equation}
where $\tfrac23$ comes from the prefactor and the sum runs over the six columns of antihat $i$.
Only diagonal elements of $M^{-1}$ are needed. Averaged over the 20 frustrated antihats of
H$_2$, Eq.~\eqref{eq:share} reproduces the value 0.638 obtained by summing over the group
variables. Averaged over the 45 antihats within $40a$ of the centre of H$_4$ the share is 0.6425, over the
106 antihats within $60a$ it is 0.6419, and over the 628 antihats whose centroids lie at a distance of at least $15a$ from the rim it is 0.6428. The doubly degenerate position is thus
occupied on about 64\% of the antihats rather than 67\%: the ratio of occupations of the two
positions is close to 1.8 instead of 2. In imaging experiments on arrays in which the
nearest-neighbour degeneracy is not lifted, this ratio is a direct measure of the correlations
between antihat units.

\begin{figure}[!htb]
\centering
\includegraphics[width=\textwidth]{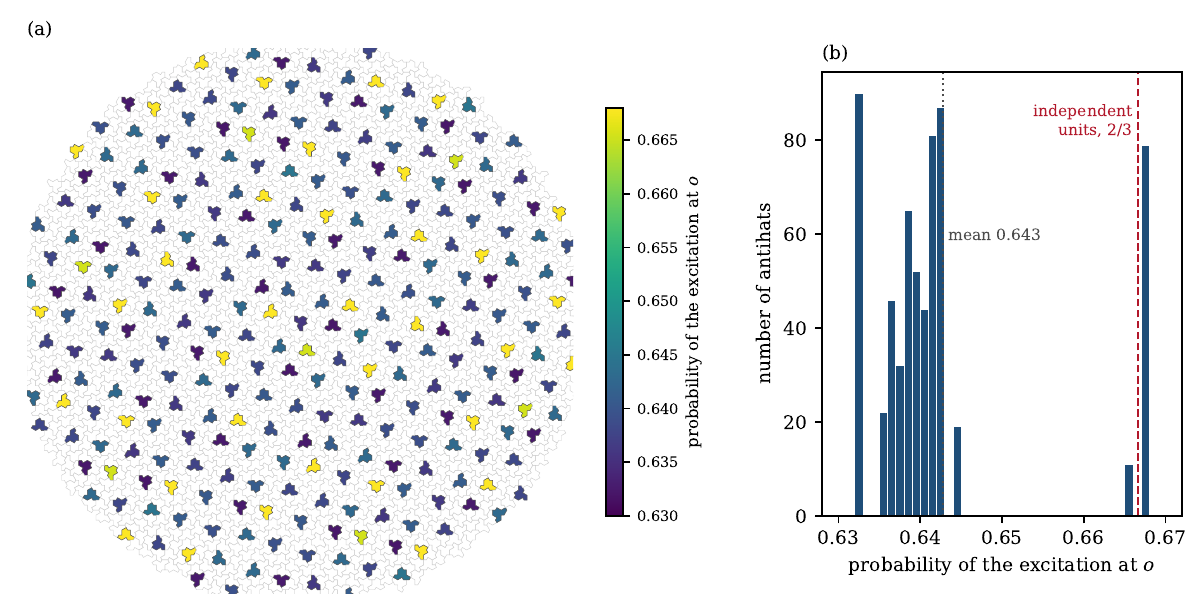}
\caption{(a) Probability $P_i$ that the caged excitation sits at the doubly degenerate vertex
$o$, from Eq.~\eqref{eq:share}, for the antihats in a disc of radius $95a$ about the centre of
H$_4$; antihats whose centroids lie closer than $15a$ to the rim are grey. (b) Histogram of $P_i$ for the 628 antihats of H$_4$ whose centroids lie at least $15a$ from the rim, with their mean (dotted line) and the value
$\tfrac23$ for independent units (dashed line).}
\label{fig:share}
\end{figure}

Figure~\ref{fig:share} shows $P_i$ antihat by antihat. The values fall into two separate bands:
538 of the 628 antihats, 86\%, have $0.632\le P_i\le0.645$, and the other 90 have
$0.665\le P_i\le0.668$, close to the value $\tfrac23$ of an independent unit. Among the 485 antihats whose centroids lie at least $30a$ from the rim, the 74 of the upper band are exactly
those whose triangle $o$ lies, besides its two loops through three triangles, on a loop through
four triangles. The two bands thus reflect two local environments of the antihat in the tiling,
distinguished by the loops of the reduced network that pass through its triangle.

\newon
\section{Correlations between rigid groups}\label{sec:corr}

The weights of the supertile expansion of Section~\ref{sec:kw} and the share of
Section~\ref{sec:position} depend on the correlations of the ground-state ensemble, but they do
not give their range. We define the correlation of two rigid groups $g$ and $h$ as
\begin{equation}
C_{gh}=\langle X_gX_h\rangle ,
\end{equation}
the average being taken over the ground states counted by Eq.~\eqref{eq:W}, all with the same
weight. The reversal of all the moments maps ground states onto ground states, so that
$\langle X_g\rangle=0$. All the moments of a rigid group reverse together, so the correlation of
a magnet of $g$ with a magnet of $h$ equals $\pm C_{gh}$. The sign of $C_{gh}$ depends on the
reference orientations chosen for the two groups, and only $|C_{gh}|$ is of interest.

The correlation follows from the star representation of Section~\ref{sec:kw}. Let $v$ be a vertex
whose rule fixes the relative orientations of its legs: a bend, a cross, a T vertex in its ground
level or the lock at a vertex $n$. The factor $\prod_k(1+\eta_k\sigma_vs_k)$ of its star vanishes
unless $s_k=\eta_k\sigma_v$ for every leg. In every term that contributes to $W$ the auxiliary
spin $\sigma_v$ therefore equals $X_g$ up to a fixed sign, $g$ being the rigid group that
contains the legs of $v$. Let $u$ and $v$ be two such vertices, in the groups $g$ and $h$. Inserting
$\sigma_u\sigma_v$ in the sum that leads to Eq.~\eqref{eq:Weven}, and summing over the edge
variables as before, gives
\begin{equation}
C_{gh}=\pm\langle\sigma_u\sigma_v\rangle,\qquad
\langle\sigma_u\sigma_v\rangle
=\frac{\sum_{\{\sigma\}}\sigma_u\sigma_v\prod_{e\in G_*}(1+w_e\sigma_e\sigma'_e)}
{\sum_{\{\sigma\}}\prod_{e\in G_*}(1+w_e\sigma_e\sigma'_e)}
=\frac{Z_{uv}(G_*,w)}{Z_{\rm even}(G_*,w)} ,
\end{equation}
where $\sigma_e$ and $\sigma'_e$ are the auxiliary spins at the two ends of the edge $e$. The
sum over the auxiliary spins keeps, in the denominator, the subgraphs of $G_*$ in which every
vertex has even degree and, in the numerator, the subgraphs $\Gamma$ in which $u$ and $v$ have
odd degree and every other vertex has even degree; $Z_{uv}$ is the sum of
$\prod_{e\in\Gamma}w_e$ over the latter.

Let $\gamma$ be a path of $G_*$ from $u$ to $v$. For a subgraph $\Gamma$ of the second kind, the
symmetric difference $\Gamma'=\Gamma\,\triangle\,\gamma$ is an even subgraph, and
$\Gamma\mapsto\Gamma'$ is a bijection between the two families. An edge of $\gamma$ belongs to
exactly one of $\Gamma$ and $\Gamma'$, so that
\begin{equation}
\prod_{e\in\Gamma}w_e=\Bigl(\prod_{e\in\gamma}w_e\Bigr)\prod_{e\in\Gamma'}w'_e,\qquad
w'_e=\begin{cases}1/w_e,& e\in\gamma,\\ w_e,&\text{otherwise,}\end{cases}
\end{equation}
and therefore
\begin{equation}
\langle\sigma_u\sigma_v\rangle=\Bigl(\prod_{e\in\gamma}w_e\Bigr)\,
\frac{Z_{\rm even}(G_*,w')}{Z_{\rm even}(G_*,w)} .
\label{eq:twopoint}
\end{equation}
By Eq.~\eqref{eq:kw}, the square of this ratio is $\det(I-\Lambda')/\det(I-\Lambda)$, where
$\Lambda'$ is built with the weights $w'$. The weight of an edge multiplies the two columns of
$\Lambda$ that correspond to its two directions, so that $\Lambda'=\Lambda D$ with $D$ diagonal,
$D_{cc}=1/w_e^2$ on the two columns of every edge $e$ of $\gamma$ and $D_{cc}=1$ on all the
others. With $M=I-\Lambda$, as in Section~\ref{sec:position}, we have $\Lambda=I-M$ and
\begin{equation}
M^{-1}(I-\Lambda D)=M^{-1}\bigl[(I-D)+MD\bigr]=D+M^{-1}(I-D).
\end{equation}
The matrix $I-D$ vanishes outside the columns of $\gamma$. The right-hand side therefore
coincides with the identity in every other column, and its determinant is that of its block on
the columns of $\gamma$, which we denote by the subscript $\gamma$. Hence
\begin{equation}
C_{gh}^2=\Bigl(\prod_{e\in\gamma}w_e^2\Bigr)\det\bigl[D+M^{-1}(I-D)\bigr]_{\gamma} .
\label{eq:corr}
\end{equation}
An edge both of whose legs end at rules of the rigid kind has $w_e=\pm1$ and $D_{cc}=1$, and
drops out of Eq.~\eqref{eq:corr}. On all the patches considered here every other edge has one
leg at a triangle and the other at a rule of the rigid kind, so that $w_e^2=-\tfrac13$ and
$D_{cc}=-3$. If $\gamma$ contains $n_\gamma$ such edges and $G_\gamma$ denotes the block of
$M^{-1}$ on their $2n_\gamma$ columns, Eq.~\eqref{eq:corr} becomes
\begin{equation}
C_{gh}^2=(-3)^{-n_\gamma}\det\bigl(4G_\gamma-3I\bigr).
\label{eq:corr3}
\end{equation}
The correlation of any two groups thus follows from the factorisation of $M$ already used for
Eq.~\eqref{eq:share}, through a determinant whose order is twice the number of edges of the path
that have a leg at a triangle. The right-hand side of Eq.~\eqref{eq:corr3} must be real, lie
between 0 and 1, and not depend on the choice of the vertices $u$ and $v$ or of the path.

We have tested Eq.~\eqref{eq:corr3} against the summation over the group variables of
Section~\ref{sec:kw}, which, carried out with $X_g$ fixed, gives the probability that $X_h=X_g$
for every other group $h$, and hence $C_{gh}$. For the supertiles P$_3$ and F$_3$ we took the 12
groups nearest to the centre and, for each of them, all the other groups that contain a vertex
with a rule of the rigid kind; the remaining groups are fragments of one or two magnets on the
rim. For these 8\,640 and 10\,092 pairs the two values of $C_{gh}^2$ differ by less than
$10^{-14}$, and the two values of $|C_{gh}|$ by less than two parts in $10^{10}$ for the 2\,799
and 2\,806 pairs with $|C_{gh}|\ge10^{-4}$.

The supertile H$_4$ has a point at a distance $136a$ from its rim. We took as sources the 40
rigid groups nearest to that point, all within $12a$ of it, and evaluated Eq.~\eqref{eq:corr3}
for every group whose centroid lies within $50a$ of the centroid of the source. This gives
31\,323 pairs, none of which involves a group closer than $76a$ to the rim, and requires 6\,984
columns of the inverse of a matrix of order 103\,728, each obtained by one back-substitution;
the paths were chosen so as to cross the smallest number of edges with a leg at a triangle. The
values of $C_{gh}^2$ have imaginary parts below $3\times10^{-16}$ and lie between 0 and 0.31. For
40 pairs drawn at random, other vertices $u$ and $v$ of the same two groups and another path
change $C_{gh}^2$ by less than $10^{-15}$.

\begin{figure}[!htb]
\centering
\includegraphics[width=0.65\textwidth]{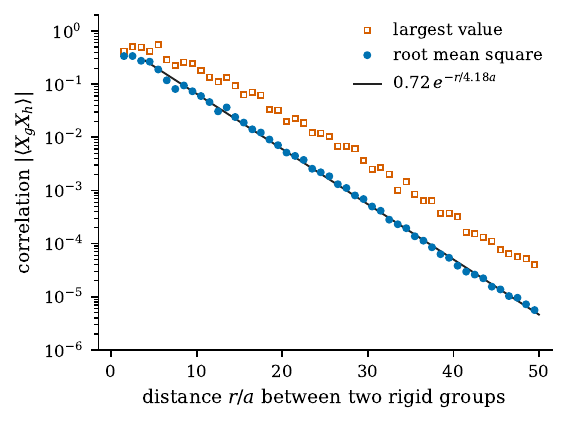}
\caption{\newon Correlations between rigid groups in the interior of the supertile H$_4$: root mean
square (circles) and largest value (squares) of $|\langle X_gX_h\rangle|$ over the pairs of
groups whose centroids lie at a distance between $r-a/2$ and $r+a/2$, from Eq.~\eqref{eq:corr3},
for the 31\,323 pairs described in the text. The line is the fit of Eq.~\eqref{eq:xi}.}
\label{fig:corr}
\end{figure}

Figure~\ref{fig:corr} shows the root mean square $C(r)$ of $C_{gh}$ over the pairs whose
centroids lie at a distance between $r-a/2$ and $r+a/2$, together with the largest $|C_{gh}|$
among the same pairs. Both decrease exponentially, $C(r)$ by more than four decades between
$r=4a$ and $r=50a$. A least-squares fit of a straight line to $\ln C(r)$ on $4\le r/a<50$ gives
\begin{equation}
C(r)\simeq0.72\,e^{-r/\xi},\qquad \xi=4.2(1)\,a ;
\label{eq:xi}
\end{equation}
the nearer and the farther half of this range give $\xi=4.33a$ and $4.16a$. The largest
correlation at a given distance decreases with a length of $4.6a$, and the median of
$|C_{gh}|$ with $3.9a$. A power law does not describe the data: fitted to the nearer and to the
farther half of the range, its exponent is 2.95 and 9.05.

The correlation length is thus comparable to the extent of a single antihat unit, the group A
reaching $4.7a$ from its centroid, and it is less than half the mean distance between
neighbouring antihats, $(8\sqrt3/f)^{1/2}a=10.4a$, the area of a tile being $8\sqrt3\,a^2$. A
range this short is consistent with the accuracy of Pauling's estimate. It also bears on the
remainder of the supertile expansion of Section~\ref{sec:kw}. The supertiles of level 3 and
higher are much larger than $\xi$; the supertile H$_3$, for instance, has a point at $52a$ from
its rim. The weight of such a supertile, which measures the correlations that appear when its
children are joined, is therefore expected to originate within a few correlation lengths of the
interfaces between the children, and not to grow from one level to the next faster than the
number of vertices on these interfaces, which grows as the rim does. This is the faster of the
two growth laws between which the ratios of successive levels were assumed to lie in
Section~\ref{sec:kw}. The exponential decay thus supports the bound on the remainder used
there.
\newoff

\section{Conclusions}\label{sec:concl}

The ground-state manifold of the monotile spin ice in the nearest-neighbour model of
Ref.~\cite{wang} has a simple exact structure. The excitation caged on each antihat is forced by
a single closed loop of rigid constraints, and the two vertices that can carry it act together as
one not-all-equal constraint on three groups of magnets, exactly like a three-fold vertex. The
ground states are therefore those of a zero-temperature Ising antiferromagnet on a planar network
of triangles, with one triangle per tile and one more per antihat. Because the frequencies of all
the elements of this network are known exactly, the Pauling estimate is the closed expression
$\tfrac1{10}[\ln\tfrac32+f\ln6]=0.063360$ per magnet in the field $\mathbb Q(\sqrt5)$. The exact
bulk entropy, $0.06260(1)\,\kB$ per magnet, lies 1.2\% below it. The size of this error is
that of Pauling's estimate for water ice, but its sign is the opposite one. For the ice rule
Pauling's count is a rigorous lower bound on every graph, and for not-all-equal networks it
remains one when every group of magnets has at most two legs and every loop is positive, as in
kagome ice; the monotile network meets neither condition. Adding to Pauling's count the two
negative loops attached to each antihat gives the closed estimate~\eqref{eq:pauling3}, $0.29\%$
below the exact value. The Monte Carlo value of
Ref.~\cite{wang}, $0.062\,\kB$ for an open patch of 763 tiles, agrees with this number. The
independent-cluster estimate of the same reference, $0.072\,\kB$, is higher because, according to
the formula given there, it applies the Y rule only at the Y vertices that join three border
clusters, whereas the tiling has one Y vertex per tile and most of them involve an antihat unit.

The exact evaluation rests on two facts that are not specific to the hat tiling: every local rule
of the ground state, including the frustrated pair of T vertices, can be written as a decorated
star, and the resulting even-subgraph sum lives on the planar graph of the tiling, where the
Kac--Ward determinant applies. The same method gives the ground-state entropy of artificial spin
ices on other tilings whose vertex rules reduce to rigid locks and not-all-equal constraints, and
the loop expansion explains the sign of the deviation from Pauling's estimate through the way the
magnetic flux crosses the rigid groups. For the monotile spin ice every antihat lies on two of the loops of shortest length, both
negative, and these loops outweigh all the others of that length, so the caged charges both create the
degeneracy and reduce it below its Pauling value. The determinant also yields local observables,
such as the share of antihats whose excitation occupies its doubly degenerate position, about
64\% on average, with two distinct bands across the tiling that correspond to two local
environments of the antihat. \new{The inverse of the Kac--Ward matrix gives, in addition, the
correlation of any two rigid groups through a determinant of small order. The correlations decay
exponentially with a correlation length of $4.2(1)$ short edges, less than half the mean distance
between antihats, which is consistent with the accuracy of Pauling's estimate and supports the
estimate of the remainder of the supertile expansion.} Two limitations should be kept in mind. The definition of the ground state \new{assumes the order of
the defect energies of Eq.~\eqref{eq:cond}, which holds for the arrays of Ref.~\cite{wang} according
to their simulations but not for point dipoles placed at the centres of the edges}; and the long-range part of the dipolar interaction, which
Ref.~\cite{wang} shows to lift the degeneracy of the antihat units, is outside the model.

\ack{J.B. appreciates fruitful discussions with Maria Vallespir-Socias, Joana Rossell\'o, Margalida
Batle, Maria del Mar Batle, and Regina Batle. J.B. received no funding for the present work.}

\data{The data and the \new{programs that generate} the patches, the exact counts\new{,} the determinants
\new{and the correlations} are available from the author on reasonable request.}

\end{document}